\pdfoutput=1
\documentclass[aps,pra,reprint,amsmath,amssymb,superscriptaddress]{revtex4-2}
\usepackage[T1]{fontenc}
\usepackage{lmodern}
\usepackage{graphicx}
\usepackage{bm}
\usepackage{booktabs}
\usepackage{placeins}
\usepackage{etoolbox}
\AtBeginEnvironment{thebibliography}{\interlinepenalty=10000}
\usepackage[colorlinks=true,linkcolor=black,citecolor=black,urlcolor=black]{hyperref}
\input{glyphtounicode}
\hypersetup{pdftitle={Kerr-enhanced spin-magnon coupling for protected NV-center quantum batteries}}
\begin{document}
	\title{Kerr-enhanced spin-magnon coupling for protected NV-center quantum batteries}
	\author{Cheng-Tai Wu}
	\affiliation{School of Physical Science and Technology, Suzhou University of Science and Technology, Suzhou, Jiangsu 215009, People's Republic of China}
	\author{Tao-Feng Gan}
	\affiliation{School of Physical Science and Technology, Suzhou University of Science and Technology, Suzhou, Jiangsu 215009, People's Republic of China}
	\author{Qing-Yun Qian}
	\altaffiliation{Corresponding author}
	\email{qingyunq.physica@gmail.com}
	\affiliation{The Hong Kong University of Science and Technology (Guangzhou), Nansha, Guangzhou, Guangdong 511400, People's Republic of China}
	\author{Xiang Hao}
	\altaffiliation{Corresponding author}
	\email{xhao@mail.usts.edu.cn}
	\affiliation{School of Physical Science and Technology, Suzhou University of Science and Technology, Suzhou, Jiangsu 215009, People's Republic of China}
	\affiliation{Pacific Institute of Theoretical Physics, Department of Physics and Astronomy, University of British Columbia, 6224 Agricultural Road, Vancouver, BC V6T 1Z1, Canada}

\begin{abstract}
Coupling a quantum battery to an auxiliary bosonic mode is a common route to slowing its discharge, and stronger coupling is often pursued as stronger protection. Here we protect a nitrogen-vacancy (NV) center quantum battery from environmental decoherence with driven, Kerr-nonlinear magnons in a yttrium-iron-garnet (YIG) sphere, and benchmark it against a linear magnon and a bare NV with the same intrinsic relaxation rate $\gamma_{\mathrm{NV}}$. We find that the coupling strength sets when the stored energy can be retrieved, not how fast it decays. The decay is set by dissipation alone: the energy revivals follow a closed-form envelope whose ratio to the bare battery grows exponentially whenever $\kappa<2\gamma_{\mathrm{NV}}$, and below a universal Lambert-$W$ threshold even the first revival beats the bare battery for any underdamped coupling. Kerr squeezing, tuned via two experimentally accessible control parameters (the pump amplitude and the magnon detuning), enhances the coupling but leaves this envelope unchanged. Instead, it shortens the revival period nearly fourfold, giving ten rather than two work-extractable revivals for our parameters, shorter on-demand waits, and a growing tolerance to readout-timing errors. Intriguingly, between revivals the energy is held in a Wigner-negative magnon state, yet it returns to an almost uncorrelated NV and remains locally extractable. These results demonstrate a robust design rule for solid-state quantum batteries: low-loss magnons protect the stored energy, while Kerr pumping provides fast access to it.
\end{abstract}

	\maketitle

\section{Introduction}\label{sec:introduction}

A quantum battery stores energy in the excited states of a quantum system~\cite{Campaioli2024,Zhang2025,Khadim2026,Singh2026}. Nitrogen-vacancy (NV) centers in diamond are an attractive solid-state platform: the $m_s=0$ and $m_s=-1$ sublevels of the spin-1 ground state form a two-level system with a long coherence time, which can be initialized and read out optically at room temperature and is already widely used as a quantum sensor~\cite{Barry2020}. The NV spin, however, couples to lattice vibrations, paramagnetic impurities, and other degrees of freedom, so the stored energy decays exponentially on the longitudinal relaxation time $T_1$, rather than the inhomogeneous dephasing time $T_2^*$~\cite{SelfDischarge2025}. This uncontrolled discharge is the central obstacle for NV quantum batteries~\cite{Xu2024}.

A promising strategy is to couple the NV spin to a low-loss mode that exchanges energy coherently with the spin and shields it from its environment~\cite{Zuo2024}. Yttrium-iron-garnet (YIG) is a ferrimagnetic insulator with exceptionally low magnetic damping and hosts long-lived magnon modes~\cite{Neuman2020,GonzalezBallestero2022,Zhang2014,CavityMagnonics2025}. Strong coupling between YIG magnons and superconducting qubits has been demonstrated~\cite{Tabuchi2015}, magnon-mediated qubit coupling has been characterized through dissipation measurements~\cite{Fukami2024}, and theoretical studies of single spins coupled to magnons have predicted magnon-mediated spin-spin interactions and entanglement~\cite{Fukami2021,Peng2025}. These works mostly treat the weak-coupling or Markovian regime, in which the magnons act as an additional dissipation channel. The non-Markovian dynamics of the strong-coupling regime has been examined for quantum batteries in structured photonic and other environments~\cite{Chen2025,Xu2024,Tian2025}, but remains largely unexplored for a Kerr-enhanced spin-magnon interface.

It has been proposed~\cite{JiAn2023} that this regime can be reached with the magnetocrystalline Kerr nonlinearity of a YIG sphere~\cite{Wang2018,Liao2024,Zhang2019}. Under a coherent microwave drive, the Kerr effect is amplified through a Bogoliubov transformation, which exponentially enhances the spin-magnon coupling and renormalizes the magnon spectrum~\cite{Xiong2022}. When the enhanced coupling passes a threshold, one or two spin-magnon bound states split off from the magnon continuum; separated from the dissipative modes, they suppress the decoherence of the spin and lead to population trapping or persistent lossless Rabi-like oscillation~\cite{JiAn2023}. That analysis includes spin-population trapping and energy backflow, but not in the framework of a quantum battery. Here we ask whether the same Kerr-enhanced coupling can protect an NV-center quantum battery, and we quantify its storage performance in the presence of the unchanged intrinsic NV environment, including when the retained energy is available and locally extractable.

We introduce the Kerr-enhanced spin-magnon coupling~\cite{JiAn2023} into an NV quantum battery model and establish a fair-benchmarking framework that compensates the displacement-induced spin drive, matches the magnon reservoir to the mode squeezing, and keeps the same intrinsic NV relaxation in every control. Three central results follow. First, revival maxima obey a closed-form polariton envelope whose ratio to the bare NV grows exponentially when the mode loss is below twice the NV relaxation rate, while a critical loss ratio guarantees first-revival energy gain for any underdamped coupling. Second, Kerr enhancement shortens the interval between revivals and the wait for on-demand readout. The timing uncertainty compatible with an energy advantage over the bare NV grows across successive Kerr revivals. Third, phase-space and entanglement diagnostics show that each cycle shelves one excitation in a Wigner-negative mode state before restoring an almost factorized NV state. Section~\ref{sec:theory} formulates the model, Sec.~\ref{sec:results} presents the single-mode storage and mechanism results, and Sec.~\ref{sec:conclusions} concludes, with multimode bound states and numerical validations placed in the Appendices.

\section{Model}
\label{sec:theory}

\subsection{NV battery and storage measures}
\label{subsec:bare}

We model the NV center as a two-level system with ground state $|g\rangle$, excited state $|e\rangle$, and transition frequency $\omega_0\approx2\pi\times2.87\;\mathrm{GHz}$~\cite{Niu2024}, with lowering and raising operators $\sigma^{-}=|g\rangle\langle e|$ and $\sigma^{+}=|e\rangle\langle g|$~\cite{Barry2020}. Its solid-state environment is treated as a bosonic reservoir (Appendix~\ref{app:bare_linear}). When the bath correlation time is much shorter than the NV dynamics, the Markovian limit gives the bare decay
\begin{equation}
	P_e^{\mathrm{bare}}(t) = e^{-2\gamma_{\mathrm{NV}}t} = e^{-t/T_1},
	\label{eq:bare_decay}
\end{equation}
where $\gamma_{\mathrm{NV}} = \pi J_{\mathrm{env}}(\omega_0)$ is the NV amplitude-relaxation rate, $J_{\mathrm{env}}$ is the environmental spectral density, and $T_1^{-1}=2\gamma_{\mathrm{NV}}$. Homogeneous Markovian dephasing instead satisfies $T_2^{-1}=(2T_1)^{-1}+\Gamma_\phi$, and $T_2^*$ also includes inhomogeneous broadening~\cite{Balasubramanian2009}; pure dephasing alone does not discharge the spin in its energy basis. Our numerical illustrations use $\gamma_{\mathrm{NV}}=1\;\mu\mathrm{s}^{-1}$, corresponding to $T_1=0.5\;\mu\mathrm{s}$.

We characterize the battery by the internal energy stored in the spin~\cite{Campaioli2024},
\begin{equation}
	E(t) = \hbar\omega_0\,P_e(t),
	\label{eq:internal_energy}
\end{equation}
and by the ergotropy, defined as the maximum work extractable from the NV by cyclic unitary operations~\cite{Allahverdyan2004,Campaioli2024},
\begin{equation}
	\begin{split}
	\mathcal{W}(t) &= \mathrm{Tr}\!\big[H_{\mathrm{NV}}\,\rho_{\mathrm{NV}}(t)\big] - \min_{U}\,\mathrm{Tr}\!\big[H_{\mathrm{NV}}\,U\rho_{\mathrm{NV}}(t)U^{\dagger}\big] \\
	&= \hbar\omega_0\max\!\big(0,\;2P_e(t)-1\big),
	\end{split}
	\label{eq:ergotropy}
\end{equation}
where $H_{\mathrm{NV}}=\hbar\omega_0\sigma^{+}\sigma^{-}$ and the minimization runs over all local unitaries $U$ acting on the NV. The second line holds because the reduced NV state remains diagonal in the energy basis under compensated storage: the initial state is invariant under joint excitation parity and the master equation is covariant under this symmetry (Sec.~\ref{subsec:driven}), giving $\rho_{\mathrm{NV}}=P_e|e\rangle\langle e|+(1-P_e)|g\rangle\langle g|$ (for $P_e>1/2$ the optimal unitary is a $\pi$ pulse inverting the populations, whereas for $P_e\leq1/2$ the state is already passive).
Positive stored energy with $P_e\leq1/2$ is locally passive; energy retention and ergotropy retention are therefore different storage criteria, a distinction that likewise governs extractable work in interacting many-body quantum batteries~\cite{Zhi2025}. The bare NV discharges completely, $P_e\to0$ and $\mathcal{W}\to0$; this exponential loss is the baseline that the YIG-coupled battery aims to overcome.

\subsection{Kerr-enhanced spin-magnon coupling}
\label{subsec:langevin_effH}

\begin{figure}[tb]
	\centering
	\includegraphics[width=\linewidth]{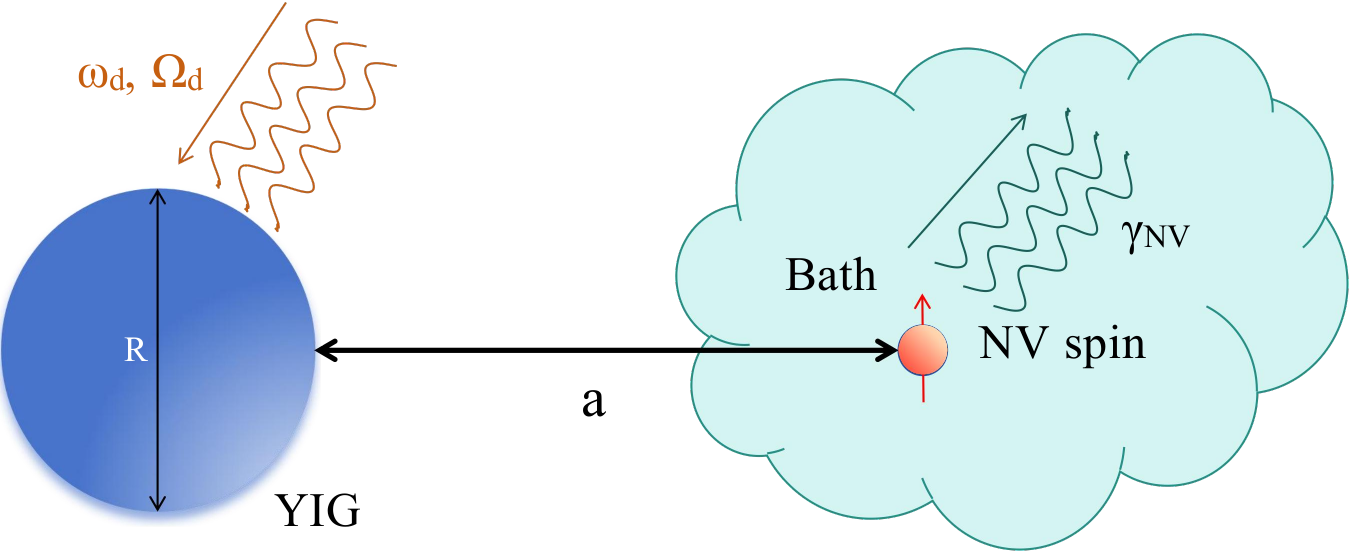}
	\caption{Schematic of the NV-YIG hybrid quantum battery. A single NV center is placed at a distance \(a\) from a YIG sphere whose magnons are driven by a microwave field, which activates the magnonic Kerr nonlinearity. The NV is embedded in a solid-state environment that causes decoherence.}
	\label{fig:model}
\end{figure}

\begin{figure*}[tb]
\centering
\includegraphics[width=\textwidth]{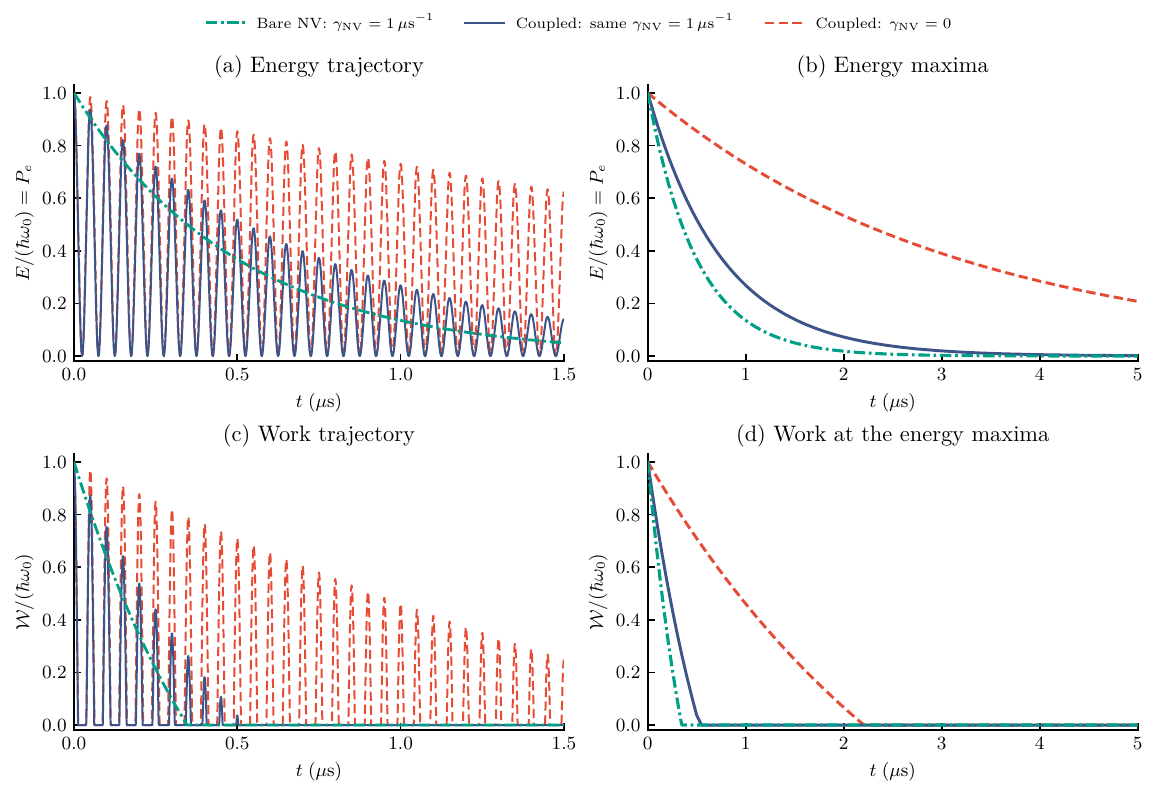}
\caption{Pseudocavity dynamics with $g/(2\pi)=10$ MHz and $\kappa/(2\pi)=0.1$ MHz. Solid blue: coupled NV with $\gamma_{\mathrm{NV}}=1\,\mu\mathrm{s}^{-1}$; dashed red: coupled NV with $\gamma_{\mathrm{NV}}=0$; dash-dotted teal: bare NV with the same $1\,\mu\mathrm{s}^{-1}$ loss. Panels (a,c) show energy and work trajectories over $0$--$1.5\;\mu\mathrm{s}$; (b,d) join the local maxima over $0$--$5\;\mu\mathrm{s}$.}
\label{fig:pseudocavity}
\end{figure*}

A YIG sphere is placed at a distance $a$ from the NV (Fig.~\ref{fig:model}), and its magnons are driven by a coherent microwave field that activates the magnetocrystalline Kerr nonlinearity. The hybrid system is described by the Hamiltonian~\cite{JiAn2023}
\begin{equation}
	\begin{split}
	\mathcal{H}_{\mathrm{Kerr}} ={}& \hbar\omega_0\sigma^{+}\sigma^{-} + \sum_k\Big[\hbar\omega_k b_k^{\dagger}b_k - \frac{\hbar K}{2}(b_k^{\dagger}b_k)^2\\
	&- \hbar\big(g_k b_k^{\dagger}\sigma^{-} - \Omega_d e^{i\phi_d} b_k^{\dagger}e^{-i\omega_d t} + \mathrm{H.c.}\big)\Big],
	\end{split}
	\label{eq:kerr_hamiltonian}
\end{equation}
where $b_k$ annihilates a magnon in the $k$-th mode with bare frequency $\omega_k$, $K$ is the Kerr coefficient (scaling inversely with the YIG sphere volume), $\hbar g_k=\mu_0\mathbf{m}\cdot\mathbf{H}_k^{*}(\mathbf{r})$ is the magnetic dipole coupling between the NV spin magnetic moment $\mathbf{m}$ and the vacuum magnetic field of the $k$-th magnon mode, and $\Omega_d$, $\omega_d$, $\phi_d$ are the amplitude, frequency, and phase of the microwave drive; $g_k$ and $\Omega_d$ are in angular-frequency units. The NV environment is unchanged throughout and is not written explicitly. As in Ref.~\cite{JiAn2023}, the YIG sphere and its environment are at low temperature, so that the magnons and the bath modes start in vacuum.

Under strong driving each magnon mode develops a large classical amplitude $\alpha_k\equiv\langle b_k\rangle$, fixed by a nonlinear stationary equation. Linearizing in the fluctuations $\delta b_k=b_k-\alpha_k$ produces a Kerr-induced squeezing term $\propto\delta b_k^2$, which a Bogoliubov transformation with squeezing parameter $r_k$ removes (Appendix~\ref{app:bare_linear}). In the frame rotating at $\omega_d$ and in the rotating-wave approximation, with the displacement-induced spin drive compensated as discussed in Sec.~\ref{subsec:driven} and the environment restored, the effective Hamiltonian is
\begin{equation}
	\begin{split}
	\mathcal{H}_{\mathrm{eff}} ={}& \hbar\Delta_0\sigma^{+}\sigma^{-} + \sum_k \hbar\zeta_k\,b_k^{\dagger}b_k - \sum_k \hbar\big(\mathcal{G}_k\,b_k^{\dagger}\sigma^{-} + \mathrm{H.c.}\big)\\
	&+ \sum_j \hbar\omega_j\,a_j^{\dagger}a_j + \sum_j \hbar\big(\lambda_j\,a_j^{\dagger}\sigma^{-} + \mathrm{H.c.}\big),
	\end{split}
	\label{eq:effective_H_complete}
\end{equation}
where $\Delta_0=\omega_0-\omega_d$, the fluctuation operator has been renamed $b_k$, and $a_j$ and $\lambda_j$ are the environmental modes and couplings. The renormalized magnon frequencies and the Kerr-enhanced coupling strengths are
\begin{equation}
	\zeta_k = \frac{\omega_k-\Pi_k}{\cosh(2r_k)}, \qquad \mathcal{G}_k = g_k\cosh r_k\simeq \frac{g_k\,e^{r_k}}{2},
	\label{eq:zeta_G}
\end{equation}
with $\Pi_k=\omega_d+2K|\alpha_k|^2$. The Kerr nonlinearity thus compresses the magnon frequencies by $\cosh(2r_k)$, shifting the band toward lower frequencies, and enhances the spin-magnon coupling exponentially, by $e^{r_k}$; the calculations below use the exact factor $\cosh r$. In the rotating frame the environmental frequencies $\omega_j$ denote detunings from the drive; the laboratory NV gap $\hbar\omega_0$, not $\hbar\Delta_0$, remains the energy unit in Eq.~\eqref{eq:internal_energy}.

\subsection{Pseudocavity approximation}
\label{subsec:pseudocavity}

When the coupling is dominated by the lowest-order Kittel mode, the magnonic spectral density $J(\zeta)\equiv J_{\mathrm{mag}}(\zeta)=\sum_k|\mathcal{G}_k|^2\delta(\zeta-\zeta_k)$ may be approximated by a single Lorentzian centered at the renormalized Kittel frequency~\cite{Delga2014,Yang2017,Gonzalez-Tudela2014,Medina2021,Tamascelle2018},
\begin{equation}
	J_{\mathrm{mag}}(\zeta) \approx \frac{J(\zeta_K)\,(\kappa/2)^2}{(\zeta-\zeta_K)^2 + (\kappa/2)^2},
	\label{eq:lorentzian}
\end{equation}
where $\kappa$, the full width at half maximum of the Kittel peak, is related to the Gilbert damping of YIG. This maps the magnon reservoir onto a single damped bosonic mode with annihilation operator $a_{\rm p}$, frequency $\zeta_K$ and dissipation rate $\kappa$, coupled to the NV with strength
\begin{equation}
	g^2 = \frac{\pi}{2}\,J(\zeta_K)\,\kappa.
	\label{eq:g_vs_J}
\end{equation}
The pseudocavity dynamics is governed by the master equation
\begin{equation}
	\begin{split}
	\dot{\rho} ={}& -i\big[\Delta_0\sigma^{+}\sigma^{-} + \zeta_K a_{\rm p}^{\dagger}a_{\rm p} - g(a_{\rm p}\sigma^{+} + a_{\rm p}^{\dagger}\sigma^{-}),\,\rho\big]\\
	&{}+ \kappa\,\mathcal{D}[a_{\rm p}]\rho+2\gamma_{\mathrm{NV}}\mathcal{D}[\sigma^-]\rho,
	\end{split}
	\label{eq:lindblad}
\end{equation}
with the Lindblad dissipator $\mathcal{D}[L]\rho = L\rho L^{\dagger} - \{L^{\dagger}L,\rho\}/2$, used throughout this paper. Equation~\eqref{eq:lindblad} is exactly solvable in the single-excitation subspace. For the initial state $|e,0\rangle$, on resonance and in the interaction picture, the NV excited-state amplitude is
\begin{equation}
\begin{gathered}
c(t)=e^{-\gamma_+t}\left[\cos(\Omega t)+\frac{\gamma_-}{\Omega}\sin(\Omega t)\right],\\
\gamma_+=\frac{\gamma_{\mathrm{NV}}+\kappa/2}{2},\quad
\gamma_-=\frac{\kappa/2-\gamma_{\mathrm{NV}}}{2},\quad \Omega=\sqrt{g^2-\gamma_-^2},
\end{gathered}
\label{eq:c_pseudocavity}
\end{equation}
which describes damped Rabi oscillations between the NV and the pseudocavity mode. The maxima of $P_e(t)=|c(t)|^2$ decay as $e^{-2\gamma_+t}$, which reduces to $e^{-\kappa t/2}$ without NV loss. With the same NV loss, they therefore decay more slowly than the bare spin when $\kappa<2\gamma_{\mathrm{NV}}$; between maxima the energy resides in the mode. General magnonic spectra are treated through the memory kernel and self-energy in Appendix~\ref{app:multimode}.

\subsection{Driven single-mode model}
\label{subsec:driven}

We now specify the driven model used for the storage results. Besides the squeezing term, the displacement produces the coherent spin term
\begin{equation}
 H_{\rm coh}/\hbar=-\sum_k g_k\alpha_k^*\sigma^-+\mathrm{H.c.}
 \label{eq:r2_coherent}
\end{equation}
This term is first order in $\alpha_k$ and survives however small the fluctuations are. In the storage protocol we cancel it with an opposite-phase spin field $H_{\rm comp}=-H_{\rm coh}$; an uncompensated control, which retains it, is discussed in Appendix~\ref{app:r2_validation}.

For a single mode with bare coupling $g_0$ and squeezing parameter $r$, retaining the counter-rotating terms in the squeezed frame gives
\begin{equation}
 \begin{split}
 H_s/\hbar ={}& \Delta_0\sigma^+\sigma^- + \zeta b^\dagger b
 - g_0\cosh r\,(b^\dagger\sigma^- + b\sigma^+)\\
 &- g_0\sinh r\,(b\sigma^- + b^\dagger\sigma^+)\\
 &- \Omega_{\rm res}(\sigma^- + \sigma^+).
 \end{split}
 \label{eq:r2_full_h}
\end{equation}
Here $\Omega_{\rm res}=0$ for exact compensation and $g_0\alpha$ for no compensation. Equation~\eqref{eq:effective_H_complete} is its rotating-wave limit; the numerical results below retain the counter-rotating terms in a truncated Fock space checked for convergence. A given $r$ at fixed $\zeta$ is realized by changing the pump and the bare magnon detuning together along the nonlinear stationary branch given in Appendix~\ref{app:r2_validation}.

The same transformation acts on the reservoir. With $a_f=\cosh r\,b+\sinh r\,b^\dagger$ denoting the physical fluctuation, ordinary zero-temperature damping has the jump operator $\sqrt{\kappa}\,a_f$ and leaves the squeezed mode with occupation $\sinh^2r$. We therefore consider a reservoir engineered to match the mode squeezing, with physical jump $\sqrt{\kappa_{\rm eng}}[\cosh r_e\,a_f-e^{i\phi_e}\sinh r_e\,a_f^\dagger]$. In the squeezed frame this becomes $\sqrt{\kappa_{\rm eng}}(u b+v b^\dagger)$, where
\begin{align}
 u&=\cosh r_e\cosh r-e^{i\phi_e}\sinh r_e\sinh r,\nonumber\\
 v&=\cosh r_e\sinh r-e^{i\phi_e}\sinh r_e\cosh r.
 \label{eq:r2_matching}
\end{align}
The storage protocol uses $r_e=r$, $\phi_e=0$, and $\kappa_{\rm eng}=\kappa$, giving $u=1,v=0$ and the effective jump $\sqrt{\kappa}\,b$. With the dissipator of Eq.~\eqref{eq:lindblad}, the mode and NV losses enter as $\kappa\mathcal D[b]\rho$ and $2\gamma_{\rm NV}\mathcal D[\sigma^-]\rho$. Under joint parity $P=(-1)^{b^\dagger b+\sigma^+\sigma^-}$, both jump operators change sign, leaving their dissipators invariant. The compensated Hamiltonian commutes with $P$ even with the counter-rotating terms, whereas a residual coherent spin drive breaks this symmetry.

\begin{figure*}[tb]
\centering\includegraphics[width=\linewidth]{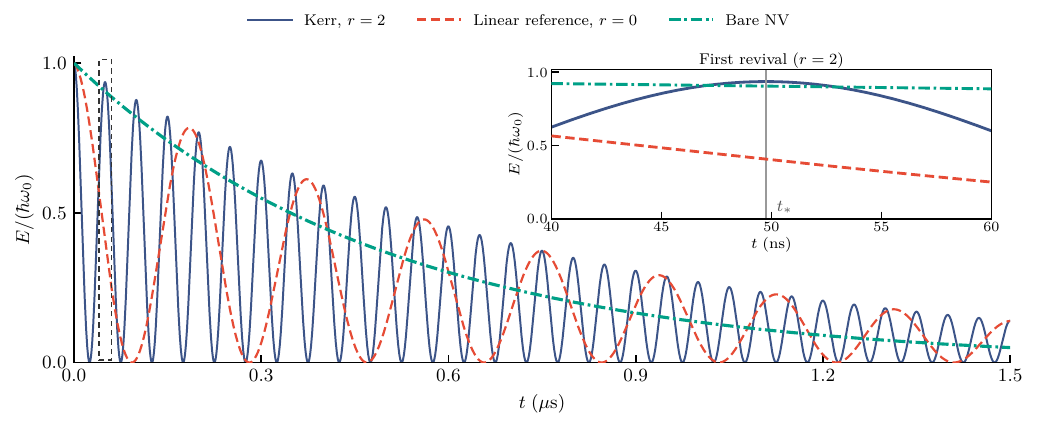}
\caption{Compensated storage with the same intrinsic NV relaxation in every curve. Energy trajectories over $0$--$1.5\,\mu\mathrm{s}$ (computed to $2.5\,\mu\mathrm{s}$) for the $r=2$ Kerr battery (solid blue), the linear reference ($r=0$, dashed red), and the bare NV (dash-dotted teal). Inset: enlargement of the dashed-box interval ($40$--$60$ ns) near the first $r=2$ revival; the vertical line marks the readout time $t_*$.}
\label{fig:r2_storage}
\end{figure*}

For the storage comparison in Sec.~\ref{sec:results}, the Kerr battery ($r=2$), the linear reference ($r=0$), and the bare NV share the same laboratory NV gap $\omega_0/(2\pi)=2.87$ GHz, bare spin-magnon coupling $g_0$, and intrinsic relaxation $\gamma_{\rm NV}=1\,\mu\mathrm{s}^{-1}$. Taking the Kittel peak frequency $\zeta/(2\pi)=537$ MHz from Ref.~\cite{JiAn2023} fixes the resonant drive at $\omega_d=\omega_0-\zeta=2\pi\times2.333$ GHz, and we retain the linewidth $\kappa/(2\pi)=0.1$ MHz of Fig.~\ref{fig:pseudocavity}. Anchoring the $r_{\rm ref}=2$ exchange coupling to $10$ MHz sets
\begin{equation}
 g_0=\frac{2\pi\times10\;\mathrm{MHz}}{\cosh 2},\qquad
 g_{\rm ex}(r)=g_0\cosh r,
 \label{eq:r2_target_matching}
\end{equation}
or $g_0/(2\pi)\simeq2.66$ MHz, so the Kerr battery matches Fig.~\ref{fig:pseudocavity} while the undriven linear reference keeps the same bare geometry $g_0$, $\zeta$, and losses. We set $K=0.01\,\mathrm{rad}/\mu\mathrm{s}$ (stationary pump branch in Appendix~\ref{app:r2_validation}) and apply compensated spin driving throughout; as shown in Appendix~\ref{app:r2_validation}, uncompensated driving excites even an initially ground-state NV. Dynamics are integrated over $0$--$2.5\,\mu\mathrm{s}=5T_1$, with Fig.~\ref{fig:r2_storage} displaying $0$--$1.5\,\mu\mathrm{s}$.

In the simulations, the uncoupled driven magnon is first prepared in its stationary Gaussian state, and the NV is then initialized in $|e\rangle$ or $|g\rangle$. The vacuum single-excitation treatment of the multimode spectrum in Appendix~\ref{app:multimode} corresponds to the compensated, matched-reservoir, rotating-wave limit of this model.

\section{Results}
\label{sec:results}

We first show that coupling to a low-loss mode slows the discharge of the NV (Sec.~\ref{subsec:pseudocavity_results}). We then compare the Kerr battery, the linear reference, and the bare NV at the first revival and derive the closed-form law that fixes the storage gain from the loss rates alone (Sec.~\ref{sec:r2_results}). Section~\ref{subsec:timing} shows that Kerr enhancement acts instead on the timing of the revivals, and Sec.~\ref{sec:r2_mechanism} identifies where the energy resides during each exchange cycle.

\subsection{Pseudocavity benchmark}
\label{subsec:pseudocavity_results}

Figure~\ref{fig:pseudocavity} shows the pseudocavity dynamics of Eq.~\eqref{eq:c_pseudocavity} for $g/(2\pi)=10$ MHz and $\kappa/(2\pi)=0.1$ MHz, appropriate when the Kittel mode dominates the magnonic spectral density~\cite{JiAn2023}. Neglecting intrinsic NV loss ($\gamma_{\mathrm{NV}}=0$, red dashed) leaves the revival envelope near $62\%$ at $1.5\,\mu\mathrm{s}$ and grossly overestimates storage. Retaining the same $\gamma_{\mathrm{NV}}=1\,\mu\mathrm{s}^{-1}$ in both curves provides a fair baseline: because $\kappa\simeq0.63\,\mu\mathrm{s}^{-1}<2\gamma_{\mathrm{NV}}$, the excitation spends half of each cycle in the lower-loss mode, reducing the revival decay rate from $2\gamma_{\mathrm{NV}}$ to $\gamma_{\mathrm{NV}}+\kappa/2$. By $1.5\,\mu\mathrm{s}$, the coupled revivals remain near $14\%$, compared with $e^{-3}\approx5\%$ for the bare NV [Figs.~\ref{fig:pseudocavity}(a,b)]. The contrast is sharper for the ergotropy [Figs.~\ref{fig:pseudocavity}(c,d)]: the bare NV becomes permanently passive once $P_e<1/2$, whereas the coupled NV repeatedly recovers finite ergotropy at later revivals. Since this protection requires only $\kappa<2\gamma_{\mathrm{NV}}$, what does Kerr enhancement add? We answer this question by comparing the driven Kerr battery with the linear reference at fixed bare coupling.

\subsection{First-revival readout and revival law}
\label{sec:r2_results}

We read out the stored energy at $t_*(r)$, the first resolved revival of the compensated trajectory, and evaluate the bare NV and the linear reference at the same time (Fig.~\ref{fig:r2_storage}). Experimentally, readout means ending the storage stage---for example by detuning the NV or switching off the pump---so that the retained energy can be used or measured optically. Because all three cases share the same intrinsic rate $\gamma_{\rm NV}$ while $\kappa<2\gamma_{\rm NV}$, the Kerr revival at $t_*=49.7$ ns beats the same-time bare NV ($E/(\hbar\omega_0)=0.937$ versus $0.905$; ergotropies in Table~\ref{tab:r2_peaks}). Meanwhile, Kerr squeezing enhances the coupling by $\cosh 2\simeq3.76$ and accelerates the exchange cycle. The Kerr battery therefore returns while the linear reference is still mid-transfer ($0.407$) and also exceeds the linear reference's own first revival ($0.784$ at $185$ ns), which suffers more relaxation along the shared decay envelope. An initially ground-state control remains below $6\times10^{-5}$ at $t_*$, confirming that the retained energy originates from the charged battery rather than the microwave pump; the full $0\le r\le 2$ revival dataset is compiled in Table~\ref{tab:r2_peaks} of Appendix~\ref{app:r2_validation}.

\begin{figure*}[tb]
\centering\includegraphics[width=0.88\linewidth]{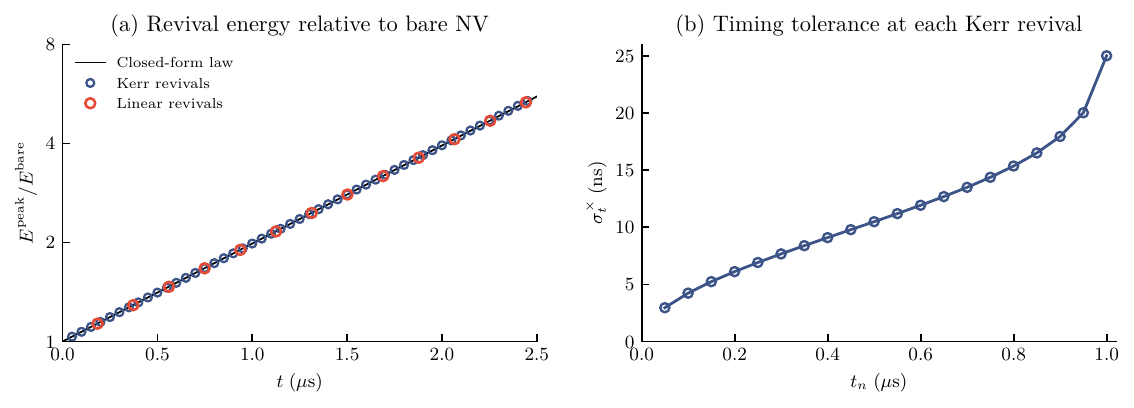}
\caption{Revival law and readout timing for the data of Fig.~\ref{fig:r2_storage}. (a) Energy of every resolved revival divided by the bare-NV energy at the same time, on a logarithmic scale; the black line is Eq.~\eqref{eq:r2_envelope} with the $r=2$ prefactor and no fitted parameter. (b) Timing tolerance $\sigma_t^{\times}$ at each Kerr revival up to $1\,\mu\mathrm{s}$: for Gaussian timing errors with $\sigma_t<\sigma_t^{\times}$, the averaged Kerr readout exceeds the bare NV under the same distribution. Markers denote resolved revivals.}
\label{fig:r2_readout}
\end{figure*}

The revivals obey a closed-form law. In the compensated rotating-wave limit, the NV amplitude is Eq.~\eqref{eq:c_pseudocavity} with $g\to g_{\rm ex}$. Since $c(t)$ is real, its revivals are the extrema of $c(t)$ after its first zero, where $\dot c=0$:
\begin{equation}
 \tan(\Omega t_n)=-\frac{\gamma_{\rm NV}\Omega}{g_{\rm ex}^2+\gamma_{\rm NV}\gamma_-},\qquad t_{n+1}-t_n=\frac{\pi}{\Omega}.
 \label{eq:r2_peak_times}
\end{equation}
Eliminating the trigonometric factors with $\dot c(t_n)=0$ gives $|c(t_n)|^2=g_{\rm ex}^2e^{-2\gamma_+t_n}/(g_{\rm ex}^2+\gamma_{\rm NV}\kappa/2)$. Relative to the bare decay $e^{-2\gamma_{\rm NV}t}$, every revival therefore satisfies
\begin{equation}
 \frac{E^{\rm peak}(t_n)}{E^{\rm bare}(t_n)}=\frac{g_{\rm ex}^2}{g_{\rm ex}^2+\gamma_{\rm NV}\kappa/2}\,e^{(\gamma_{\rm NV}-\kappa/2)t_n}.
 \label{eq:r2_envelope}
\end{equation}
This recovers the polariton decay rate $\gamma_{\rm NV}+\kappa/2$ of resonant emitter-cavity coupling~\cite{Diniz2011} while supplying the exact revival times and prefactor. Crucially, the ratio to the bare NV grows exponentially whenever $\kappa<2\gamma_{\rm NV}$, whereas $\kappa>2\gamma_{\rm NV}$ accelerates discharge. Without fitted parameters, Eq.~\eqref{eq:r2_envelope} reproduces every resolved revival of the full model [Fig.~\ref{fig:r2_readout}(a)], lifting the revival-to-bare ratio from near unity at the first Kerr revival to nearly twofold at $1\,\mu\mathrm{s}$ and over fivefold at $2.45\,\mu\mathrm{s}$ (envelope accuracy is summarized in Appendix~\ref{app:r2_validation}).

Equation~\eqref{eq:r2_envelope} also fixes when the first revival already beats the bare NV. Write $\eta=\kappa/(2\gamma_{\rm NV})$. Here the dissipative prefactor $g_{\rm ex}^2/(g_{\rm ex}^2+\gamma_{\rm NV}\kappa/2)<1$ competes against the exponential gain $e^{(\gamma_{\rm NV}-\kappa/2)t_1}>1$ for $\eta<1$ (for $\eta\geq1$, both factors suppress the revival and the ratio stays below unity for all underdamped couplings). At large $g_{\rm ex}$ on the low-loss branch ($0\leq\eta<1$), the ratio approaches unity from above; near the overdamped boundary $g_{\rm ex}\to|\gamma_-|^+$, the first revival time approaches $t_1\to1/|\gamma_-|+1/\gamma_+$ and the ratio tends to $x^2e^{2(1+x)}$ with $x=(1-\eta)/(1+\eta)$. Minimizing the exact ratio over all underdamped couplings shows no lower interior value, so the exponential gain beats the prefactor penalty for every underdamped coupling when
\begin{equation}
 \eta<\eta_c=\frac{1-x_c}{1+x_c}\simeq0.564,\qquad x_c e^{1+x_c}=1,
 \label{eq:r2_first_peak}
\end{equation}
i.e., $x_c=W(e^{-1})\simeq0.278$ with $W$ the Lambert $W$ function. For $\eta_c<\eta<1$, weak underdamped couplings lose to the prefactor penalty and beat the bare NV only above a threshold coupling. Our parameters, $\eta=0.314$, lie well inside the unconditional regime.

\begin{figure*}[tb]
\centering\includegraphics[width=0.88\linewidth]{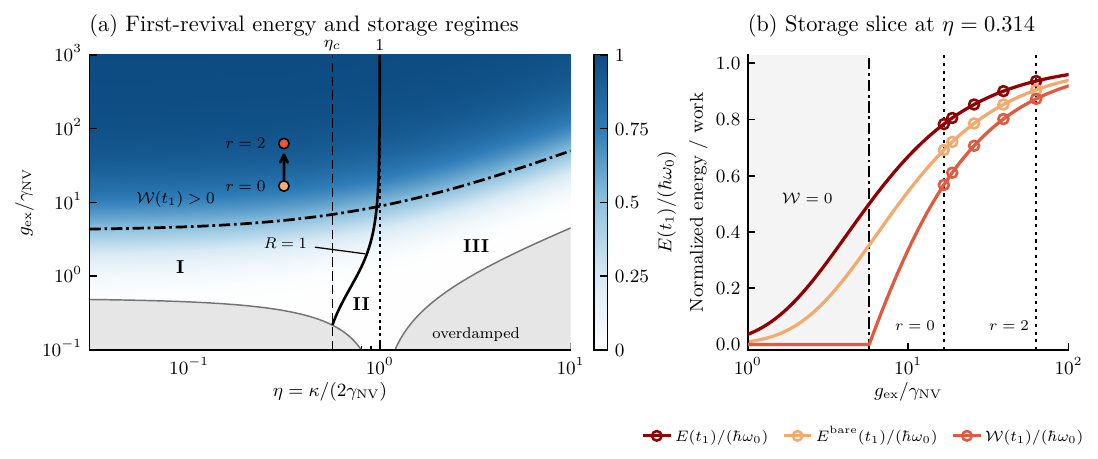}
\caption{Dimensionless first-revival storage phase diagram from Eqs.~\eqref{eq:r2_peak_times}--\eqref{eq:r2_first_peak}. (a) First-revival energy $E(t_1)/(\hbar\omega_0)$ versus loss ratio $\eta=\kappa/(2\gamma_{\mathrm{NV}})$ and normalized coupling $g_{\mathrm{ex}}/\gamma_{\mathrm{NV}}$ (overdamped region shaded gray). Vertical lines $\eta=\eta_c$ (dashed) and $\eta=1$ (dotted) separate unconditional protection ($R\equiv E(t_1)/E^{\mathrm{bare}}(t_1)>1$, regime~I), conditional protection above the solid $R=1$ contour (regime~II), and accelerated discharge ($R<1$, regime~III); the dash-dotted $E(t_1)=\hbar\omega_0/2$ curve marks the $\mathcal{W}(t_1)>0$ threshold, and the vertical arrow traces $r=0\to2$ at $\eta=0.314$. (b) Constant-$\eta$ slice at $\eta=0.314$ comparing the parameter-free analytical curves (solid) with full-model compensated simulations (open circles, Table~\ref{tab:r2_peaks}); the shaded zone indicates passive retention ($\mathcal{W}=0$), and the dash-dotted vertical line marks the analytical onset of positive ergotropy. All five simulated coupling strengths lie above this threshold.}
\label{fig:r2_phase}
\end{figure*}

Figure~\ref{fig:r2_phase} separates the orthogonal roles of dissipation and Kerr squeezing across the $(\eta,g_{\mathrm{ex}}/\gamma_{\mathrm{NV}})$ plane. The loss ratio $\eta$ sets the horizontal position across the three protection regimes---unconditional (I), conditional (II), and accelerated discharge (III)---whereas entering the active work-extraction region ($\mathcal{W}(t_1)>0$, above $E(t_1)=\hbar\omega_0/2$) requires sufficiently strong coupling along the vertical axis even inside regime~I. Because Kerr squeezing enhances $g_{\mathrm{ex}}=g_0\cosh r$ without changing $\eta$, tuning $r$ moves the operating point strictly upward [Fig.~\ref{fig:r2_phase}(a)]. Along our $\eta=0.314$ slice [Fig.~\ref{fig:r2_phase}(b)], positive local ergotropy sets in at $g_{\mathrm{ex}}/\gamma_{\mathrm{NV}}\simeq5.71$, and all five full-model simulations agree with the analytical curves on the active side, lifting the first-revival local ergotropy from $0.567$ ($r=0$) to $0.873$ ($r=2$, Table~\ref{tab:r2_peaks}).

\begin{figure*}[tbp]
\centering\includegraphics[width=0.92\linewidth]{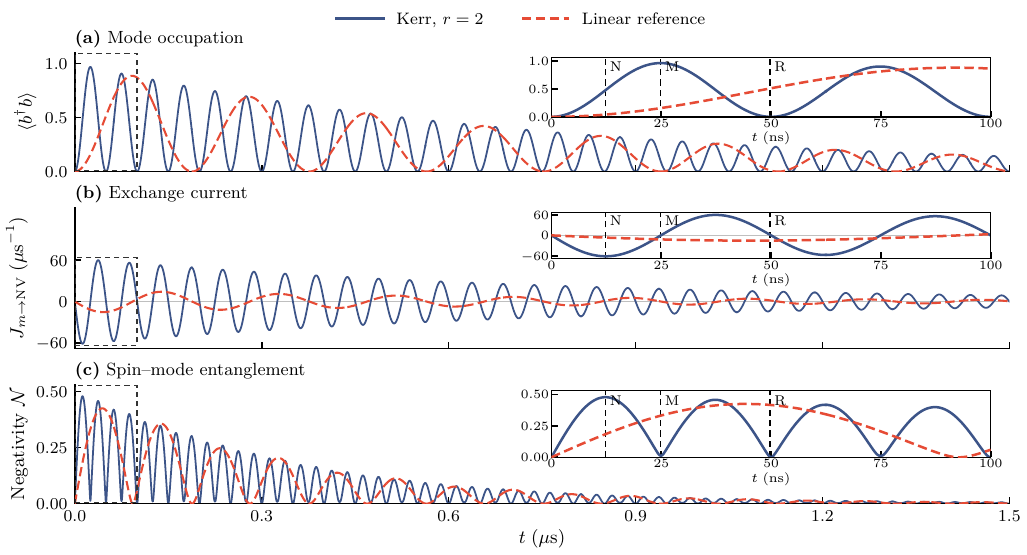}
\caption{Exchange mechanism for the $r=2$ Kerr battery and the linear reference, both with the same bare coupling and NV loss, over $0$--$1.5\,\mu\mathrm{s}$ (computed to $2.5\,\mu\mathrm{s}$). Panels show (a) occupation of the diagonalized mode $b$, (b) coherent exchange current toward the NV (exchange term only), and (c) spin-mode negativity. Insets enlarge the $0$--$100$ ns dashed-box interval; dashed vertical lines N, M, and R mark the first Kerr negativity peak, mode-occupation peak, and NV revival.}
\label{fig:r2_mechanism}
\end{figure*}

\subsection{Revival frequency and readout timing}
\label{subsec:timing}

Because the exponential envelope $e^{(\gamma_{\rm NV}-\kappa/2)t}$ of Eq.~\eqref{eq:r2_envelope} depends only on the loss rates, it is shared by the linear reference. Kerr enhancement instead sets how finely that envelope is sampled: with $\Omega\simeq g_{\rm ex}\propto\cosh r$, the revival spacing $\pi/\Omega$ drops by a factor of $\cosh 2\simeq3.76$, from $188$ ns at $r=0$ to $50.0$ ns at $r=2$. This denser sampling explains the extended active window. The shared envelope falls below $\hbar\omega_0/2$ at $t_{\rm act}=\ln 2/(\gamma_{\rm NV}+\kappa/2)\simeq0.527\,\mu\mathrm{s}$. Sampling it every $50.0$ ns, the Kerr clock catches ten active revivals and sustains positive ergotropy up to $0.503\,\mu\mathrm{s}$ (versus $0.347\,\mu\mathrm{s}$ for the bare NV). Sampling it every $188$ ns, the linear clock catches only two and turns passive by $0.399\,\mu\mathrm{s}$; its third revival, at $0.561\,\mu\mathrm{s}$, already lies below $\hbar\omega_0/2$.

Each revival also tolerates timing errors of several nanoseconds. Averaging the readout energy over a Gaussian timing distribution of standard deviation $\sigma_t$ centered on the $n$th Kerr revival defines the crossover width $\sigma_t^{\times}$ where the Kerr average equals that of the bare NV under the same kernel. Because later revivals rise further above the bare NV, $\sigma_t^{\times}$ widens monotonically along the envelope [Fig.~\ref{fig:r2_readout}(b)]: from $2.96$ ns at the first revival to $10.5$ ns at the tenth (the last active revival), remaining compatible with standard nanosecond microwave pulse control in NV centers~\cite{Barry2020}. As $E^{\rm peak}/E^{\rm bare}$ approaches $2$ near $t=\ln 2/(\gamma_{\rm NV}-\kappa/2)\simeq1.01\,\mu\mathrm{s}$, $\sigma_t^{\times}$ climbs steeply to $25.0$ ns; Eq.~\eqref{eq:r2_envelope} implies that beyond this time even a cycle-averaged readout exceeds the bare NV.

The faster clock likewise improves on-demand readout. For a request arriving uniformly over $0$--$2.44\,\mu\mathrm{s}$ (preceding the final resolved revival near $2.45\,\mu\mathrm{s}$) and fulfilled at the next revival, the mean wait scales as $\pi/(2g_{\rm ex})$---nearly fourfold shorter for Kerr ($25.1$ ns) than for the linear reference ($93.9$ ns). Compared with the linear reference, the Kerr battery delivers a higher mean energy ($0.289\hbar\omega_0$ versus $0.263\hbar\omega_0$) and beats the bare NV on more requests ($98.0\%$ versus $92.5\%$). Even after waiting, it delivers more than immediate readout of the bare NV at the request time ($0.203\hbar\omega_0$).

\subsection{Exchange cycle and phase-space dynamics}
\label{sec:r2_mechanism}

To see where the energy resides between revivals, we examine the diagonalized mode occupation $\langle b^\dagger b\rangle$ [Fig.~\ref{fig:r2_mechanism}(a)] alongside two joint-state diagnostics: the coherent exchange current toward the NV, $J_{m\to\rm NV}=-i\,\mathrm{Tr}\{[\sigma^+\sigma^-,H_{\rm ex}/\hbar]\rho\}$ with $H_{\rm ex}$ the $g_0\cosh r$ term of Eq.~\eqref{eq:r2_full_h} [Fig.~\ref{fig:r2_mechanism}(b)], and the spin-mode negativity $\mathcal N=(\|\rho^{T_{\rm NV}}\|_1-1)/2$~\cite{Vidal2002} [Fig.~\ref{fig:r2_mechanism}(c)]. In the Bogoliubov basis, each cycle closely follows a single-quantum swap $|e,0\rangle\to|g,1\rangle\to|e,0\rangle$ through three recurring stages. First, near a quarter period ($t_N=12.3$ ns for the Kerr battery), the excitation is equally shared and the negativity peaks at $\mathcal N=0.48$, close to the maximal value $1/2$ of a single-excitation Bell state [Fig.~\ref{fig:r2_mechanism}(c)]. Second, at the half cycle ($t_M=24.8$ ns), the mode occupation approaches unity while $J_{m\to\rm NV}$ reverses sign to drive energy back toward the spin [Figs.~\ref{fig:r2_mechanism}(a,b)]; the joint state is then close to the product $|g,1\rangle$ ($\mathcal N=0.013$), with the energy almost entirely in the magnon. Finally, at the full-cycle readout ($t_R=t_*\simeq49.75$ ns), both $\langle b^\dagger b\rangle$ and $\mathcal N$ drop by more than two orders of magnitude relative to their maxima ($\mathcal N=3.3\times10^{-3}$; Appendix~\ref{app:r2_validation}): the excitation has returned and the joint state nearly factorizes, with the mode back in its vacuum. This matters for storage, because energy left in the mode or in spin-mode correlations cannot be extracted by local operations on the NV; near-factorization at $t_R$ means that almost all of the retained energy is locally accessible. The linear reference executes the same sequence almost four times more slowly, so at $t_*$ roughly half an excitation remains stored in the mode with strong residual spin-mode entanglement.

\begin{figure*}[tbp]
\centering\includegraphics[width=0.91\linewidth]{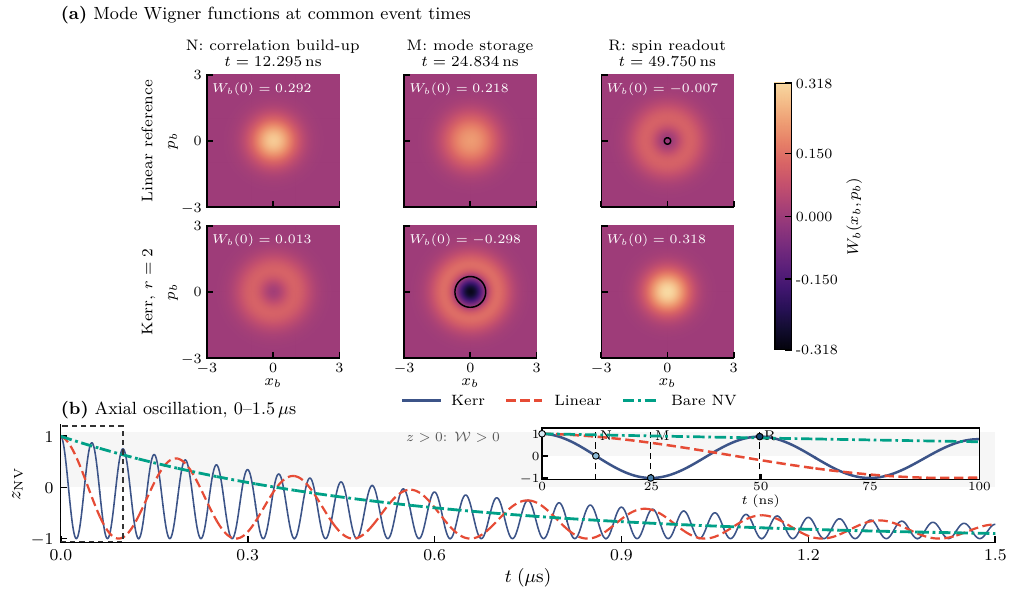}
\caption{State evolution at the common times N, M, and R of Fig.~\ref{fig:r2_mechanism}. (a) Reduced Wigner functions of the diagonalized mode for the linear reference (upper) and the $r=2$ Kerr battery (lower), on the common linear color scale $[-1/\pi,1/\pi]$; black contours mark $W_b=0$. (b) Bloch $z$ components of the NV for the Kerr, linear, and bare cases over $0$--$1.5\,\mu\mathrm{s}$; the inset enlarges the $0$--$100$ ns dashed-box interval, where circles mark the Kerr curve at $t=0$, N, M, and R. The gray band $z>0$, i.e., $P_e>1/2$, is where the NV alone has positive local ergotropy.}
\label{fig:r2_wigner}
\end{figure*}

Figure~\ref{fig:r2_wigner} visualizes this cycle in the reduced phase space of the Bogoliubov mode $b=(x_b+ip_b)/\sqrt2$ and along the NV Bloch $z$ axis. We plot its Wigner function $W_b(x_b,p_b)$, normalized by $\int W_b\,dx_b\,dp_b=1$ so that the vacuum peaks at $W_b(0)=1/\pi$. Because $b$ is defined after removing the classical displacement $\alpha$ and the squeezing $r$, the $b$ vacuum is the driven stationary state, and any negativity comes from the exchanged quantum. At $t_M$, the Kerr mode reaches $W_b(0)=-0.298$ [Fig.~\ref{fig:r2_wigner}(a)], close to the single-quantum limit $-1/\pi$, directly witnessing temporary shelving in a strongly nonclassical Fock-like state (a displaced squeezed single-magnon state in the laboratory basis). By $t_R$, $W_b(0)$ returns to the vacuum value $0.318$, whereas the linear reference remains near zero ($W_b(0)=-0.007$), as expected for a nearly equal mixture of zero and one quantum. Because $\rho_{\rm NV}$ stays diagonal, the NV Bloch vector moves strictly along the $z$ axis ($z=2P_e-1$) with local ergotropy $\hbar\omega_0\max(0,z)$ [Fig.~\ref{fig:r2_wigner}(b)]: each Kerr revival lifts $z$ back into the active $z>0$ band (Sec.~\ref{subsec:timing}), so Wigner negativity marks the intermediate storage stage, while near-factorization at readout restores locally extractable work.

\FloatBarrier
\section{Discussion and Conclusions}
\label{sec:conclusions}

We have demonstrated Kerr-enhanced spin-magnon coupling as a protection mechanism for an NV-center quantum battery under compensated driving, matched reservoir squeezing, and identical intrinsic NV relaxation across all controls. In the driven single-mode regime, protection and timing cleanly decouple: dissipation sets a closed-form polariton envelope whose ratio to the bare NV grows exponentially when $\kappa<2\gamma_{\mathrm{NV}}$ (with unconditional first-revival gain below the Lambert-$W$ threshold), whereas Kerr squeezing compresses the revival period ($\propto 1/\cosh r$), producing earlier and denser active revivals, shorter on-demand readout waits, and a timing tolerance that widens along the growing envelope. Each cycle transiently shelves the excitation in a Wigner-negative mode state before nearly factorizing back onto the NV at readout, while multimode bound-state trapping becomes transient under intrinsic NV loss (Appendix~\ref{app:multimode}).

Realizing these gains imposes clear operating requirements: low magnon loss $\kappa<2\gamma_{\mathrm{NV}}$ (satisfied in high-$Q$ YIG spheres with sub-megahertz Kittel linewidths~\cite{Zhang2014,Tabuchi2015}), accurate compensation of the displacement-induced spin drive, and matched squeezed-reservoir engineering, while Kerr bistability limits the accessible squeezing parameter $r$~\cite{Wang2018}. Within these constraints, nanosecond readout windows match routine pulsed-NV control~\cite{Barry2020}, establishing a concrete experimental window for Kerr-assisted solid-state quantum energy storage. The parameters used here are model-level: at $r=2$ the stationary branch requires a Kerr shift $q/2\pi\approx15$ GHz and a bare-magnon detuning $\Delta_m/2\pi\approx44$ GHz (Table~\ref{tab:r2_parameters}), so a device realization requires a separate calibration of the Kerr coefficient and pump power.

Future work may extend this interface to multi-spin NV ensembles---comparing common versus independent baths, local versus collective work extraction, and capacity scaling in interacting many-body batteries, including nonthermalizing scarred subspaces~\cite{Zhao2025,Zhi2025}---as well as bound-state engineering for broader quantum energy-conversion protocols.

\begin{acknowledgments}
We would like to thank Professor Bill Unruh and Professor Philip C. E. Stamp for helpful discussions on related work.
\end{acknowledgments}

\section*{Data availability}
The data that support the findings of this article are available from the corresponding authors upon reasonable request.

\FloatBarrier
\appendix
\section{Bare-NV decay and Kerr linearization}
\label{app:bare_linear}

The bare NV and its environment are described by the spin-boson Hamiltonian
\begin{equation}
	\begin{split}
	H_{\mathrm{bare}} ={}& \hbar\omega_0\,\sigma^{+}\sigma^{-} + \sum_j \hbar\omega_j\,a_j^{\dagger}a_j\\
	&+ \sum_j \hbar\big(\lambda_j\,a_j^{\dagger}\sigma^{-} + \lambda_j^{*}\,a_j\sigma^{+}\big),
	\end{split}
	\label{eq:bare_hamiltonian}
\end{equation}
where $a_j$ annihilates a bosonic bath mode of frequency $\omega_j$ and $\lambda_j$ is its coupling (in frequency units) to the NV. The excitation number $N=\sigma^{+}\sigma^{-}+\sum_j a_j^{\dagger}a_j$ commutes with $H_{\mathrm{bare}}$, so the initial state $|e,\{0_j\}\rangle$ evolves in the single-excitation manifold,
\begin{equation}
	|\psi(t)\rangle = c(t)\,|e,\{0_j\}\rangle + \sum_j e_j(t)\,|g,1_j\rangle .
	\label{eq:single_excitation_ansatz}
\end{equation}
The Schr\"{o}dinger equation gives
\begin{align}
	\dot{c}(t) &= -i\omega_0\,c(t) - i\sum_j \lambda_j^{*}\,e_j(t), \label{eq:c_dot_bare} \\
	\dot{e}_j(t) &= -i\omega_j\,e_j(t) - i\lambda_j\,c(t) .
\end{align}
Integrating the second equation and inserting the result into the first leads to the exact integro-differential equation
\begin{equation}
	\dot{c}(t) + i\omega_0\,c(t) + \int_0^t f_{\mathrm{env}}(t-\tau)\,c(\tau)\,d\tau = 0, \qquad c(0)=1,
	\label{eq:ide_bare}
\end{equation}
with the environmental memory kernel
\begin{equation}
	f_{\mathrm{env}}(t) = \sum_j |\lambda_j|^2\,e^{-i\omega_j t} = \int_0^{\infty} J_{\mathrm{env}}(\omega)\,e^{-i\omega t}\,d\omega
	\label{eq:memory_kernel_env}
\end{equation}
and $J_{\mathrm{env}}(\omega)=\sum_j|\lambda_j|^2\delta(\omega-\omega_j)$. When the spectral density is approximately flat around $\omega_0$, the memory integral reduces to a local damping term and yields Eq.~\eqref{eq:bare_decay}.

The driven magnons of Eq.~\eqref{eq:kerr_hamiltonian} obey the Heisenberg-Langevin equation
\begin{equation}
	\begin{split}
	\frac{db_k}{dt} ={}& -i\Big[(\omega_k-\omega_d)b_k - Kb_k^{\dagger}b_k^2 - g_k\sigma^{-} + \Omega_d e^{i\phi_d}\Big]\\
	&- \Gamma_0 b_k + \sqrt{2\Gamma_0}\,\mathcal{F}_{\mathrm{noise}},
	\end{split}
	\label{eq:langevin_equation}
\end{equation}
where $\Gamma_0$ is the intrinsic magnon amplitude damping rate, so that the magnon population decays at $\kappa=2\Gamma_0$, and $\mathcal{F}_{\mathrm{noise}}$ is the associated zero-mean noise operator. Taking the stationary expectation value with $b_k = \alpha_k + \delta b_k$, the mean-field approximation $\langle b_k^{\dagger}b_k^2\rangle \simeq |\alpha_k|^2\alpha_k$, and the spin backaction neglected gives
\begin{equation}
	\alpha_k=-\frac{\Omega_d e^{i\phi_d}}{\omega_k-\omega_d-K|\alpha_k|^2-i\Gamma_0}.
	\label{eq:steady_state_b}
\end{equation}
The nonlinear shift selects the driven branch and must be kept at large squeezing. For one mode the drive phase $\phi_d$ can make $\alpha_k$ real. For several modes, Eq.~\eqref{eq:steady_state_b} generally gives different phases $\theta_k=\arg\alpha_k$ for a common drive. In the following quadratic Hamiltonian we use local phase conventions $b_k'=e^{-i\theta_k}b_k$, so each displacement becomes $|\alpha_k|$ and the coupling multiplying $b_k^{\prime\dagger}\sigma^-$ becomes $g_k'=e^{-i\theta_k}g_k$. We suppress the primes below. In the frame rotating with $H_0 = \hbar\omega_d(\sigma^{+}\sigma^{-}+\sum_k b_k^{\dagger}b_k)$, cancellation of the spin drive in Eq.~\eqref{eq:r2_coherent} gives the quadratic fluctuation Hamiltonian~\cite{JiAn2023}
\begin{equation}
	\begin{split}
	\mathcal{H}_{\mathrm{Linear}} ={}& \hbar\Delta_0\sigma^{+}\sigma^{-} + \sum_k\Big[\hbar(\omega_k-\Pi_k)\delta b_k^{\dagger}\delta b_k\\
	&- \hbar\big(g_k\delta b_k^{\dagger}\sigma^{-} + \frac{\mathcal{K}_k}{2}\delta b_k^2 + \mathrm{H.c.}\big)\Big],
	\end{split}
	\label{eq:linearized_H}
\end{equation}
with $\mathcal{K}_k=K|\alpha_k|^2$. The $\delta b_k^2$ term is the single-mode squeezing generated by the Kerr nonlinearity. The Bogoliubov transformation $S = \exp\!\big[\sum_k\frac{r_k}{2}(\delta b_k^2 - \delta b_k^{\dagger 2})\big]$ with~\cite{Xiong2022}
\begin{equation}
	r_k = \frac{1}{4}\ln\!\Big(\frac{\omega_k-\Pi_k+\mathcal{K}_k}{\omega_k-\Pi_k-\mathcal{K}_k}\Big)
	\label{eq:rk_definition}
\end{equation}
maps $S\delta b_k S^{\dagger} = \cosh(r_k)\delta b_k + \sinh(r_k)\delta b_k^{\dagger}$, which removes the squeezing terms and modifies the coupling to the NV. Dropping the counter-rotating terms gives Eqs.~\eqref{eq:effective_H_complete} and \eqref{eq:zeta_G}. We use $H\mapsto S H S^\dagger$; the opposite convention changes no effective frequency or coupling magnitude. The small ordering shift of the Kerr frequency is absorbed into $\omega_k$.

\section{Memory kernel, self-energy, and multimode bound states}
\label{app:multimode}

\subsection{Memory kernel and self-energy}

In the compensated rotating-wave limit, with the transformed modes and the reservoirs initially in vacuum, the Hamiltonian~\eqref{eq:effective_H_complete} conserves the total excitation number $N = \sigma^{+}\sigma^{-} + \sum_k b_k^{\dagger}b_k + \sum_j a_j^{\dagger}a_j$. Starting from $|\Psi(0)\rangle = |e,\{0_k\},\{0_j\}\rangle$, the state evolves as
\begin{equation}
	\begin{split}
	|\Psi(t)\rangle ={}& c(t)\,|e,\{0_k\},\{0_j\}\rangle + \sum_k d_k(t)\,|g,1_k,\{0_j\}\rangle\\
	&+ \sum_j e_j(t)\,|g,\{0_k\},1_j\rangle,
	\end{split}
	\label{eq:state_expansion}
\end{equation}
with the amplitude equations~\cite{Zhang2012}
\begin{align}
	\dot{c}(t) &= -i\Delta_0\,c(t) + i\sum_k \mathcal{G}_k^{*}\,d_k(t) - i\sum_j \lambda_j^{*}\,e_j(t), \label{eq:c_dot_full}\\
	\dot{d}_k(t) &= -i\zeta_k\,d_k(t) + i\mathcal{G}_k\,c(t), \\
	\dot{e}_j(t) &= -i\omega_j\,e_j(t) - i\lambda_j\,c(t).
\end{align}
Eliminating $d_k(t)$ and $e_j(t)$ yields the closed equation for the NV survival amplitude,
\begin{equation}
	\begin{split}
	&\dot{c}(t) + i\Delta_0\,c(t) + \int_0^t \big[f_{\mathrm{mag}}(t-\tau)\\
	&\qquad + f_{\mathrm{env}}(t-\tau)\big]\,c(\tau)\,d\tau = 0, \qquad c(0)=1,
	\end{split}
	\label{eq:ide_full}
\end{equation}
with the magnon and environmental memory kernels
\begin{align}
	f_{\mathrm{mag}}(t) &= \sum_k |\mathcal{G}_k|^2\,e^{-i\zeta_k t} = \int_{\zeta_{\min}}^{\zeta_{\max}} J_{\mathrm{mag}}(\zeta)\,e^{-i\zeta t}\,d\zeta, \label{eq:f_mag}\\
	f_{\mathrm{env}}(t) &= \sum_j |\lambda_j|^2\,e^{-i\omega_j t} \approx 2\gamma_{\mathrm{NV}}\,\delta(t).
\end{align}
Here $[\zeta_{\min},\zeta_{\max}]$ is the renormalized magnon band of Eq.~\eqref{eq:bandwidth}, and the last step adopts the Markovian approximation for a broad, featureless NV relaxation reservoir; the half-weight of the delta function at the integration endpoint gives $\gamma_{\mathrm{NV}}c(t)$. The convolution accounts for the finite memory time of the magnon reservoir, which enables energy backflow from the magnons to the spin. The Laplace transform $\tilde{c}(s) = \int_0^{\infty} c(t)\,e^{-st}dt$ gives
\begin{equation}
	\tilde{c}(s) = \frac{1}{s + i\Delta_0 + \Sigma_{\mathrm{mag}}(s) + \gamma_{\mathrm{NV}}},
	\label{eq:laplace_c}
\end{equation}
with the magnonic self-energy~\cite{Zwanzig1961,Nakajima1958}
\begin{equation}
	\Sigma_{\mathrm{mag}}(s) = \int_{\zeta_{\min}}^{\zeta_{\max}} \frac{J_{\mathrm{mag}}(\zeta)}{s + i\zeta}\,d\zeta.
	\label{eq:self_energy}
\end{equation}
Its boundary value $\Sigma_{\mathrm{mag}}(0^+-i\omega)=\pi J_{\mathrm{mag}}(\omega)-i\,\mathcal{P}\int J_{\mathrm{mag}}(\zeta)/(\zeta-\omega)\,d\zeta$ has a real dissipative part and an imaginary frequency-shift part~\cite{Lonigro2022}. Poles of $\tilde{c}(s)$ on the imaginary axis correspond to bound states that do not decay, whereas poles in the left half-plane describe damped modes. This formulation contains both the pseudocavity approximation and the exact bound-state analysis~\cite{Vacchini2023,Ivander2024}.

\subsection{Three-peak spectrum and bound states}

At small NV-YIG distances or large $r$, higher-order Walker modes gain spectral weight beyond the single Lorentzian of Eq.~\eqref{eq:lorentzian}~\cite{Bittencourt2023,Zhuang2024}. Assuming uniform shift $\Pi$ and squeezing $r$ in Eq.~\eqref{eq:zeta_G}, the magnetostatic band of the sphere spans~\cite{JiAn2023,Neuman2020,Walker1957,Fletcher1959}
\begin{equation}
 \zeta_{\min} = \frac{\gamma h_0 - \Pi}{\cosh(2r)}, \qquad \zeta_{\max} = \frac{\gamma(h_0+M_s/2) - \Pi}{\cosh(2r)},
 \label{eq:bandwidth}
\end{equation}
with gyromagnetic ratio $\gamma$, static field $h_0$, and saturation magnetization $M_s$. Rather than reconstructing the full Green tensor, we adopt a three-peak effective spectrum with an effective near-field scaling $a^{-3/2}$,
\begin{equation}
 \begin{gathered}
 J(\zeta)=\mathbf 1_{[\zeta_{\min},\zeta_{\max}]}(\zeta)\sum_{m=1}^{3}\frac{g_m^2}{\pi}\,\frac{\kappa/2}{(\zeta-\zeta_m)^2+(\kappa/2)^2},\\
 g_m=g_0\cosh r\,\sqrt{w_m}\left(\frac{a_{\rm ref}}{a}\right)^{3/2},
 \end{gathered}
 \label{eq:three_peak}
\end{equation}
where $\mathbf 1_{[\zeta_{\min},\zeta_{\max}]}$ is the band indicator function. Following Ref.~\cite{JiAn2023}, at $r=2$ the peaks lie at $\zeta_m/(2\pi)=537$, $549$, and $554$ MHz inside the band $[476,567]$ MHz, with linewidth $\kappa$, weights $w_1{:}w_2{:}w_3=14{:}6{:}4$ ($w_1=1$), and $a_{\rm ref}=17$ nm matching $g_1=g_{\rm ex}(r)$. As in Sec.~\ref{subsec:driven}, $\zeta_1$ and the NV stay at $537$ MHz for all $r\in[1,2]$ (keeping the band positive), while the other peaks and band edges shift about $\zeta_1$ as $1/\cosh(2r)$.

The single-excitation evolution follows Eqs.~\eqref{eq:ide_full}--\eqref{eq:self_energy}. Because $\Sigma_{\mathrm{mag}}(-i\omega)$ is purely imaginary outside the band, any $\gamma_{\mathrm{NV}}>0$ rules out nondecaying poles. Setting $\gamma_{\mathrm{NV}}=0$ and $s=-iE/\hbar$ (eigenenergy $E$) gives
\begin{equation}
 \frac{E}{\hbar} = \Delta_0 + \int_{\zeta_{\min}}^{\zeta_{\max}} \frac{J(\zeta)}{E/\hbar - \zeta}\,d\zeta \equiv Y(E),
 \label{eq:pole_equation}
\end{equation}
whose real roots $E_j^b$ outside $[\hbar\zeta_{\min},\hbar\zeta_{\max}]$ (one per monotonic branch of $Y$) carry residues
\begin{equation}
 Z_j = \Big[\,1 + \int_{\zeta_{\min}}^{\zeta_{\max}} \frac{J(\zeta)}{(E_j^b/\hbar - \zeta)^2}\,d\zeta\,\Big]^{-1}.
 \label{eq:residue}
\end{equation}
After the continuum dephases, the lossless time-averaged population is~\cite{Ji2022,Yu2025}
\begin{equation}
 \overline P_e = \lim_{T\to\infty}\frac{1}{T}\int_0^T |c(t)|^2dt = \sum_{j} Z_j^2,
 \label{eq:Pe_inf}
\end{equation}
with two bound states adding a beating term $2Z_-Z_+\cos(\Delta\omega t)$ [$\Delta\omega=(E_+^b-E_-^b)/\hbar$] to $P_e(t)$. (Each hard band edge yields a formal logarithmic root of negligible weight unless it splits off appreciably, and weak dissipative tails in a physical Green tensor make trapping long-lived rather than permanent.)

At $r=2$, scanning $4\leq a\leq30$ nm finds appreciable roots ($Z_j>0.01$) below $a=5.9$ nm (lower) and $a=10.8$ nm (upper). Representative points are $a=4$ nm (both roots, $Z_-=0.511$, $Z_+=0.485$, $\overline P_e=0.496$; onset at $r\geq1.80$ and $1.50$), $a=7$ nm (upper root only, $\overline P_e=0.210$; onset at $r\geq1.78$), and $a=20$ nm (none).

Although $\overline P_e<1/2$ gives zero ergotropy for the time-averaged state, $\mathcal{W}(\overline{\rho_{\mathrm{NV}}})=0$, convexity of Eq.~\eqref{eq:ergotropy} implies $\overline{\mathcal{W}(t)}=\hbar\omega_0\,\overline{\max(0,\,2P_e(t)-1)}\geq\mathcal{W}(\overline{\rho_{\mathrm{NV}}})$. At $a=4$ nm ($r=2$), lossless beating $P_e(t)\simeq0.496+0.496\cos(\Delta\omega t)$ peaks near $(Z_-+Z_+)^2\approx0.99$ ($\mathcal{W}_{\max}\approx0.98\hbar\omega_0$), giving $\overline{\mathcal{W}(t)}\approx0.31\hbar\omega_0$; at $a=7$ nm, the single root leaves $P_e(t)\simeq0.210<1/2$, so both time-averaged and asymptotic instantaneous states are passive.

Restoring $\gamma_{\mathrm{NV}}=1\,\mu\mathrm{s}^{-1}$ removes permanent trapping. At fixed sampling times $(0.5,\,1,\,2.5)\,\mu\mathrm{s}$ (which catch different oscillation phases), the $r=2$ ratio $E/E^{\mathrm{bare}}$ is $(1.55,\,2.13,\,1.61)$ for $a=4$ nm, $(1.19,\,0.811,\,3.93)$ for $a=7$ nm, and $(0.506,\,0.066,\,2.21)$ for $a=20$ nm, confirming that finite-time gains do not require a bound state.

\section{Driven-mode parameters, controls, and numerical details}
\label{app:r2_validation}

\subsection{Stationary pump branch}

For a single mode, write $g_0$ for $g_k$, $\alpha>0$, $q=K\alpha^2$, $d_m=\Delta_m-2q$, the mode damping rate $\kappa$, and the complex pump amplitude $\varepsilon_d=\Omega_de^{i\phi_d}$. The stationary pump equation and positive-frequency stable branch are
\begin{align}
 0&=[-i(\Delta_m-K\alpha^2)-\kappa/2]\alpha-i\varepsilon_d,
 \label{eq:r2_stationary}\\
 r&=\tfrac14\ln[(d_m+q)/(d_m-q)],\qquad d_m>|q|,\nonumber\\
 \zeta&=\sqrt{d_m^2-q^2}.
 \label{eq:r2_branch}
\end{align}
\begin{table*}[tb]\centering\setlength{\tabcolsep}{6pt}
\caption{Nonlinear stationary branch of the driven single-mode model. $q$, $\Delta_m$, and $\varepsilon_d$ are in $\mathrm{rad}/\mu\mathrm{s}$; $\alpha$ is dimensionless.}\label{tab:r2_parameters}
\begin{tabular}{rrrrrr}\toprule
$r$ & $q$ & $\alpha$ & $\Delta_m$ & $\operatorname{Re}\varepsilon_d$ & $\operatorname{Im}\varepsilon_d$ \\ \midrule
0 & $0$ & $0$ & $3.37\times10^{3}$ & $0$ & $0$ \\
0.5 & $3.97\times10^{3}$ & $6.30\times10^{2}$ & $1.31\times10^{4}$ & $-5.78\times10^{6}$ & $1.98\times10^{2}$ \\
1 & $1.22\times10^{4}$ & $1.11\times10^{3}$ & $3.72\times10^{4}$ & $-2.76\times10^{7}$ & $3.48\times10^{2}$ \\
1.5 & $3.38\times10^{4}$ & $1.84\times10^{3}$ & $1.02\times10^{5}$ & $-1.25\times10^{8}$ & $5.78\times10^{2}$ \\
2 & $9.21\times10^{4}$ & $3.03\times10^{3}$ & $2.76\times10^{5}$ & $-5.59\times10^{8}$ & $9.53\times10^{2}$ \\
\bottomrule\end{tabular}
\end{table*}

Our resonance-preserving comparison uses $q=\zeta\sinh(2r)$, $d_m=\zeta\cosh(2r)$, and $\Delta_m=d_m+2q$; $\alpha$ and $\varepsilon_d$ then follow from Eq.~\eqref{eq:r2_stationary}, and the bare mode frequency is $\omega_m=\omega_d+\Delta_m$. Increasing $r$ thus means changing the pump and the bare magnon detuning together. Table~\ref{tab:r2_parameters} lists the branch. The small ordering shift is absorbed into the bare frequency of Eq.~\eqref{eq:langevin_equation}, and the linear drift eigenvalues are $-\kappa/2\pm i\zeta$ at every listed point. Initial stationary-mode states and all jump operators are transformed with the same $S\rho S^\dagger$ convention as the Hamiltonian.

A stable quadratic drift does not by itself validate the linearization. Besides $\max_t\langle a_f^\dagger a_f\rangle/|\alpha|^2\leq0.01$, we require the fluctuation-induced Kerr shift to be small compared with the softer quadrature stiffness, $2K\max_t\langle a_f^\dagger a_f\rangle/(d_m-q)\leq0.1$; both conditions hold for all $r\leq2$ considered here. The counter-rotating terms are retained throughout: at $r=1$, dropping them changes the normalized energy by up to $5.73\times10^{-5}$ over $5T_1$.

\begin{figure*}[tb]
\centering\includegraphics[width=\linewidth]{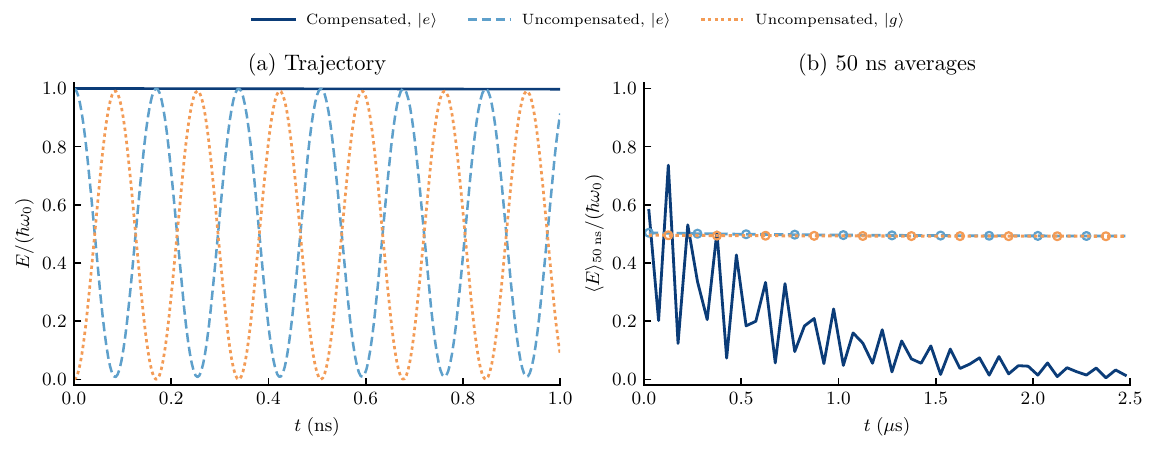}
\caption{Coherent-drive control at $r=1$. Solid dark blue: compensated, initially excited NV; dashed light blue: uncompensated, initially excited NV; dotted orange: uncompensated, initially ground-state NV. (a) Trajectories over $0$--$1$ ns; (b) nonoverlapping 50 ns means over $0$--$2.5\,\mu\mathrm{s}$, which resolve the dense oscillations; open circles mark representative means. The same NV loss is present throughout.}
\label{fig:r2_compensation}
\end{figure*}

\subsection{Coherent-drive control}

Figure~\ref{fig:r2_compensation} isolates the coherent drive of Eq.~\eqref{eq:r2_coherent}. We show $r=1$, where $g_0\alpha/(2\pi)\simeq2.94$ GHz already exceeds $g_{\rm ex}$ by nearly three orders of magnitude; since $\alpha$ increases with $r$ (Table~\ref{tab:r2_parameters}), the uncompensated drive is stronger still at $r=2$. Without compensation, an initially ground-state NV becomes excited although it starts with no stored energy. This control separates energy supplied by the driven environment from energy retained from the charged preparation, and the storage comparison of Sec.~\ref{sec:results} therefore uses compensated spin driving. Table~\ref{tab:r2_peaks} compiles the full $0\leq r\leq2$ first-revival dataset summarized in Sec.~\ref{sec:r2_results}.

\begin{table*}[tb]\centering\setlength{\tabcolsep}{5pt}
\caption{First-revival readout across squeezing $0\leq r\leq2$. All reference quantities are evaluated at $t_*(r)$ (the $r=0$ row gives the linear reference at its own first revival). $\mathcal W_{\rm Kerr}$ and $\mathcal W_{\rm bare}$ denote local ergotropy, $E_\sigma$ is the Kerr energy averaged over a Gaussian timing uncertainty $\sigma_t=2$ ns, and $E_g$ is the compensated initially ground-state Kerr control. Energies and ergotropies are normalized by $\hbar\omega_0$.}\label{tab:r2_peaks}
\begin{tabular}{rrrrrrrrr}\toprule
$r$ & $t_*$ (ns) & $E_{\rm Kerr}$ & $E_{\rm bare}$ & $E_{\rm linear}$ & $\mathcal W_{\rm Kerr}$ & $\mathcal W_{\rm bare}$ & $E_\sigma$ & $E_g$ \\ \midrule
0 & 185 & 0.784 & 0.691 & 0.784 & 0.567 & 0.383 & 0.783 & $0$ \\
0.5 & 164 & 0.805 & 0.720 & 0.694 & 0.611 & 0.441 & 0.804 & $2.80\times10^{-6}$ \\
1 & 120 & 0.853 & 0.786 & 0.169 & 0.706 & 0.572 & 0.851 & $9.28\times10^{-6}$ \\
1.5 & 79.3 & 0.901 & 0.853 & 0.0452 & 0.802 & 0.707 & 0.895 & $4.02\times10^{-5}$ \\
2 & 49.7 & 0.937 & 0.905 & 0.407 & 0.873 & 0.811 & 0.922 & $5.59\times10^{-5}$ \\
\bottomrule\end{tabular}
\end{table*}

\subsection{Numerical details}

We use the TensorCircuit-NG package~\cite{TensorCircuit2023,TensorCircuitNG2026} in double precision for the quantum-dynamics simulations. For Figs.~\ref{fig:r2_storage}, \ref{fig:r2_readout}, \ref{fig:r2_mechanism}--\ref{fig:r2_compensation}, the simulation points in Fig.~\ref{fig:r2_phase}(b), and Table~\ref{tab:r2_peaks}, we integrate the Lindblad master equation of Eq.~\eqref{eq:r2_full_h} in a truncated Fock space, verified to converge within $10^{-6}$ in cutoff, tolerances, and time spacing. For Fig.~\ref{fig:pseudocavity}, Eq.~\eqref{eq:lindblad} agrees with Eq.~\eqref{eq:c_pseudocavity}. For the multimode dynamics in Appendix~\ref{app:multimode}, we evolve the discretized single-excitation Hamiltonian on Gauss--Legendre bath nodes refined near each peak (checked against node refinement and the lossless inverse Laplace transform); bound-state roots of Eq.~\eqref{eq:pole_equation} are bracketed adaptively via standard quadrature and root finding, keeping logarithmic residues when a root cannot be resolved from a band edge.

In Fig.~\ref{fig:r2_readout}, Table~\ref{tab:r2_peaks}, and Sec.~\ref{subsec:timing}, resolved revivals are energy maxima with prominence $\geq10^{-3}$ found by quadratic interpolation, and timing-averaged energies use a common Gaussian kernel truncated at six standard deviations on the nonnegative simulated interval and renormalized. Over $0$--$2.5\,\mu\mathrm{s}$, Eq.~\eqref{eq:r2_envelope} matches the linear revivals within $10^{-9}$ and all $49$ Kerr revivals within $0.35\%$; at $t_*=49.7$ ns, the residual $r=2$ values are $\langle b^\dagger b\rangle=2.6\times10^{-4}$ and $\mathcal N=3.3\times10^{-3}$ (versus $0.511$ and $0.417$ for the linear reference).

\FloatBarrier
\bibliography{references}
\end{document}